\documentclass[pdflatex,sn-nature]{sn-jnl}% Style for submissions to Nature Portfolio journals

\usepackage{graphicx}%
\usepackage{multirow}%
\usepackage{amsmath,amssymb,amsfonts}%
\usepackage{amsthm}%
\usepackage{mathrsfs}%
\usepackage[title]{appendix}%
\usepackage{xcolor}%
\usepackage{textcomp}%
\usepackage{manyfoot}%
\usepackage{booktabs}%
\usepackage{algorithm}%
\usepackage{algorithmicx}%
\usepackage{algpseudocode}%
\usepackage{listings}%
\theoremstyle{thmstyleone}%
\theoremstyle{thmstyletwo}%

\theoremstyle{thmstylethree}%

\begin{document}

\title[	A Prograde and Aligned Orbit for the Disintegrating sub-Martian Exoplanet BD+05~4868~Ab]{	A Prograde and Aligned Orbit for the Disintegrating sub-Martian Exoplanet BD+05~4868~Ab}


\author*[1,]{\fnm{Steven} \sur{Giacalone}}\email{steveng@caltech.edu}

\author[1]{\fnm{Andrew W.} \sur{Howard}}

\author[2,3]{\fnm{Morgan} \sur{Saidel}}

\author[3]{\fnm{Heather A.} \sur{Knutson}}

\author[4]{\fnm{Lauren A.} \sur{Sgro}}

\author[5]{\fnm{Erik A.} \sur{Meier Valdés}}

\author[1]{\fnm{Gregory J.} \sur{Gilbert}}

\author[1]{\fnm{Luke B.} \sur{Handley}}

\author[6]{\fnm{Howard} \sur{Isaacson}}

\author[3]{\fnm{Konstantin} \sur{Batygin}}

% \author[7]{\fnm{Everett} \sur{Schlawin}}

\author[7]{\fnm{Eric} \sur{Gaidos}}

\author[4,6,8]{\fnm{Thomas M.} \sur{Esposito}}

\author[4,8]{\fnm{Franck} \sur{Marchis}}

\author[9]{\fnm{Michael} \sur{Beddo}}
\author[9]{\fnm{Mario} \sur{Billiani}}
\author[9]{\fnm{Randall} \sur{Blake}}
\author[9,10]{\fnm{Felipe} \sur{Braga-Ribas}}
\author[9]{\fnm{Kevin} \sur{Cross}}
\author[9]{\fnm{Karen} \sur{Fischer}}
\author[9]{\fnm{Keiichi} \sur{Fukui}}
\author[9]{\fnm{Francois} \sur{Gagnon}}
\author[9,11]{\fnm{Evante} \sur{Garza-Licudine}}
\author[9]{\fnm{Patrice} \sur{Girard}}
\author[9]{\fnm{David} \sur{Goodey}}
\author[9]{\fnm{Tateki} \sur{Goto}}
\author[9]{\fnm{Bruno} \sur{Guillet}}
\author[9]{\fnm{David} \sur{Havell}}
\author[9]{\fnm{Andre} \sur{Katterfeld}}
\author[9,12]{\fnm{Scott} \sur{Kardel}}
\author[9]{\fnm{Vamshi} \sur{Kesireddy}}
\author[9]{\fnm{Rachel} \sur{Knight}}
\author[9,13]{\fnm{Jericho} \sur{Kuehl}}
\author[9]{\fnm{Ryuichi} \sur{Kukita}}
\author[9]{\fnm{Petri} \sur{Kuossari}}
\author[9]{\fnm{Scott} \sur{Lancelle}}
\author[9]{\fnm{Alain} \sur{Lambert}}
\author[9,14]{\fnm{Stephen} \sur{Lawrence}}
\author[9]{\fnm{Liouba} \sur{Leroux}}
\author[9]{\fnm{Steeve} \sur{Loisel}}
\author[9]{\fnm{Chelsey} \sur{Logan}}
\author[9]{\fnm{Gaël} \sur{Lombart-Bidault}}
\author[9]{\fnm{Margaret A.} \sur{Loose}}
\author[9]{\fnm{Nicola} \sur{Meneghelli}}
\author[9]{\fnm{Mike} \sur{Mitchell}}
\author[9]{\fnm{Jacques} \sur{Molne}}
\author[9]{\fnm{Wataru} \sur{Ono}}
\author[9]{\fnm{Bruce} \sur{Parker}}
\author[9]{\fnm{John W.} \sur{Pickering}}
\author[9]{\fnm{Davin} \sur{Potts}}
\author[9]{\fnm{Michael} \sur{Primm}}
\author[9]{\fnm{Darren A.} \sur{Rivett}}
\author[9]{\fnm{Van} \sur{Ruckman}}
\author[9]{\fnm{Matthew} \sur{Ryno}}
\author[9]{\fnm{Fadi} \sur{Saibi}}
\author[9]{\fnm{Sophie} \sur{Saibi}}
\author[9]{\fnm{Robert} \sur{Savonnet}}
\author[9]{\fnm{Jean-Pierre} \sur{Schulz}}
\author[9]{\fnm{Masao} \sur{Shimizu}}
\author[9]{\fnm{Georges} \sur{Simard}}
\author[9,15]{\fnm{Marcelo} \sur{de Oliveira Souza}}
\author[9]{\fnm{David} \sur{Swalander}}
\author[9]{\fnm{Lydia} \sur{Tamez}}
\author[9]{\fnm{Bryan} \sur{Tobias}}
\author[9]{\fnm{Ian} \sur{Transom}}
\author[9,16]{\fnm{Ivan} \sur{Venzor}}
\author[9]{\fnm{Aad} \sur{Verveen}}
\author[9]{\fnm{Andrew} \sur{Wendelborn}}

\affil*[1]{Department of Astronomy, California Institute of Technology, Pasadena, CA 91125, USA}

\affil[2]{Carnegie Science Observatories, 813 Santa Barbara Street, Pasadena, CA 91101, USA}

\affil[3]{Division of Geological and Planetary Sciences, California Institute of Technology, Pasadena, CA 91125, USA}

\affil[4]{SETI Institute, 339 Bernardo Ave, Suite 200, Mountain View, CA 94043, USA}

\affil[5]{Department of Physics, University of Oxford, Keble Road, Oxford, OX1 3RH, UK}

\affil[6]{Department of Astronomy, University of California, Berkeley, CA 94720, USA}

% \affil[7]{Astrophysics \& Space Center, Schmidt Sciences, New York, NY 10011, USA}

\affil[7]{Department of Earth Sciences, University of Hawai’i at Mānoa, Honolulu, HI, USA}

\affil[8]{SkyMapper, 2121 Harrison Street, Suite C, San Francisco, CA 94110, USA}

\affil[9]{Unistellar Citizen Science Network}

\affil[10]{Federal University of Technology of Paraná, Curitiba, Paraná, Brazil}

\affil[11]{Arizona State University, Tempe, AZ 85281, USA}

\affil[12]{Palomar College, San Marcos, CA 92069, USA}

\affil[13]{Florida Institute of Technology, Melbourne, FL 32901, USA}

\affil[14]{Hofstra University, Hempstead, NY 11549, USA}

\affil[15]{Universidade Estadual do Norte Fluminense, Rio de Janeiro, Brazil}

\affil[16]{Universidad Autónoma de Nuevo León, San Nicolás de los Garza, Nuevo León, Mexico}


\abstract{The smallest detectable exoplanets are disintegrating planets: rocky worlds less massive than Mars orbiting so close to their stars that they shed comet-like tails of dust that obscure large fractions of the stellar surface. However, these worlds are short-lived, with mass-loss rates that are predicted to destroy them within a few million years, making them rare relative to intact planets. Only four disintegrating planets have been discovered thus far and their origin is still largely shrouded in mystery. Do these planets form quiescently like other close-in, rocky exoplanets? Or do they have more dynamically turbulent origin, beginning their lives at greater distances only to be launched inward via interactions with other planets? The tilt angle between the planet orbit and the stellar equator can discriminate between these possibilities, but this angle has never been measured for a disintegrating planet. Here, we report contemporaneous Keck Planet Finder radial velocities and CHEOPS photometry of three transits of the disintegrating planet BD+05~4868~Ab, from which we measure a projected orbital tilt of $\lambda = 14 ^\circ$ $^{+22}_{-23}$. Our measurement is consistent with alignment and excludes polar and retrograde orbits, favoring a relatively quiescent origin. BD+05~4868~Ab is the lowest-mass exoplanet with a measurement of orbital tilt to date.}

% \keywords{keyword1, Keyword2, Keyword3, Keyword4}

\maketitle

\section{Main}

\subsection*{Introduction}\label{sec1}

Disintegrating planets are among the most exotic objects in the exoplanet census. These low-mass worlds orbit so close to their host stars ($a \lesssim 0.02$~au) and have such weak gravity that they catastrophically shed material in comet-like dusty tails \cite{vanlieshout2018}. When transiting, these tails obscure significantly larger fractions of their stars than the planets themselves, which are too small to be detected in the data. As a result, these objects do not produce the symmetric, strictly periodic signal of a solid body transiting a star; they instead produce transits that are deep, asymmetric, and variable from one orbit to the next \cite{brogi2012,budaj2013,vanwerkhoven2014,vanlieshout2014,vanlieshout2016, bromely2023, gaidos2024, tusay2025}. These characteristics can make these worlds challenging to detect via traditional transiting-planet-hunting techniques \cite{croll2014,bochinski2015,riddenharper2019}. Moreover, analyses of their dusty outflows predict mass-loss rates of $0.1-10 \, M_\oplus/{\rm Gyr}$ \cite{rappaport2012,schlawin2021,hon2025}, resulting in short predicted lifetimes of only a few million years \cite{schlawin2021,curry2024}. Consequently, only four disintegrating planets have been discovered so far: Kepler-1520~b \cite{rappaport2012}, KOI-2700~b \cite{rappaport2014}, K2-22~b \cite{sanchisojeda2015}, and BD+05~4868~Ab \cite{hon2025}. 

%More detailed characterizations of these systems -- particularly Kepler-1520~b, KOI-2700~b, and K2-22~b -- has been challenging due to the faintness of their host stars ($V > 15$), which makes observations with ground-based observations infeasible.

Little is known about the properties of these planets. Most of them -- particularly Kepler-1520~b, KOI-2700~b, and K2-22~b -- orbit stars far too faint for precise follow-up observations ($V \gtrsim 15$) \cite{tusay2025}. As a result, nearly everything we have learned about these worlds has come from the shadows cast by their dusty tails in the time-series photometry. Models of these tails tell us that they must have initial masses below $\sim 0.1~M_{\oplus}$ and initial surface temperatures above about 2000~K in order for mass loss to be appreciable over the lifetime of the host star \cite{perezbecker2013,curry2024}. This constraint alone places these worlds in a mass regime an order of magnitude lower than the lowest-mass non-disintegrating exoplanets we know of, providing a window on exoplanets with a mass range comparable to Mercury, Pluto, and the Galilean moons \cite{sinukoff2013}.

We also know that these planets could not have arrived at their current orbits alone. Planet formation theory precludes the formation of rocky planets within the dust sublimation radius \cite{isella2005,kama2009,dullemond2010} and disk migration theory predicts that inward migration of rocky planets halts near or at the disk truncation radius \cite{koenigl1991,mohanty2008,leechiang2017}, both of which are $\sim 0.1$~au for Sun-like stars. Planets with masses this low are incapable of exciting tides in their host stars strong enough to shrink their orbits further \cite{leechiang2017,pulai2019}, and these initial distances are likely too large for orbital migration via star-planet magnetic interactions to take hold \cite{lainelin2012,strugarek2017,leeowen2025}. Therefore, dynamical interactions with other planets likely play an important role in transporting these planets to the close-in orbits we observe them in today \cite{sanchisojeda2014,winn2018,pulai2019,petrovich2019}.

In systems of multiple, migrating planets, the innermost planet could be forced to the edge of the disk. Investigations of systems with multiple transiting rocky planets have shown that these worlds tend to form as ``peas in a pod'', with all planets having roughly the same masses and radii \cite{millholland2017,weiss2018,otegi2022}, and likely begin in resonant chains \cite{dai2024}. Interactions between these siblings may be capable of forcing one planet close enough to the star for star-planet magnetic interactions to shrink the orbit further \cite{izidoro2017,izidoro2021,choksi2026}. Meanwhile, the surviving sub-Mars-mass planets in the systems would be completely undetectable in the Kepler and TESS data due to their small sizes \cite{adams2021,dai2018}.
Consistent with this picture, none of the four discovered systems have detected outer transiting planetary companions \cite{rappaport2012,rappaport2014,sanchisojeda2015,hon2025}.

Alternatively, it is possible that these objects instead formed much farther from their stars and were later launched inward \cite{winn2018}. Such incursions are sometimes leveraged to explain the formation of the asteroid belt and the delivery of volatiles to the inner Solar System \cite{walsh2011,obrien2014}.  Dynamical transport of small, rocky bodies from the outer system to the direct vicinity of the star is also a plausible explanation for observed prevalence of rocky debris in orbit around and in the photospheres of white dwarfs \cite{vanderburg2015,vanderbosch2020,manser2019,zuckerman2010,koester2014,gansicke2012,debes2002,bonsor2011,debes2012,mustill2018,petrovich2017,batygin2026}. 

These different scenarios for the origin of disintegrating planet progenitors should imprint on their orbit in different ways; some should leave the planet mostly aligned with the disk in which it formed, whereas others could result in an orbit that is significantly inclined relative to its initial orientation.

\subsection*{Orbital tilt angle as a record of dynamical history}\label{sec2}

The angle between the orbital plane of a planet and the equator of its host star - referred to here as the orbital tilt (although also commonly referred to as stellar obliquity) - is a powerful tracer of how a close-in planet was delivered to its current orbit. Relatively quiescent migration mechanisms typically induce very small tilts, if any at all, with respect to the protoplanetary disks in which the planets formed. For context, the orbits of the planets in the Solar System are tilted no more than $8^\circ$ with the equator of the Sun. Dynamically turbulent migration mechanisms can result in orbits that are significantly tilted, polar, or retrograde with respect to the primordial disk \cite{winn2015, albrecht2022}.

\begin{figure}[p]
	\centering
	\includegraphics[width=0.3\textwidth]{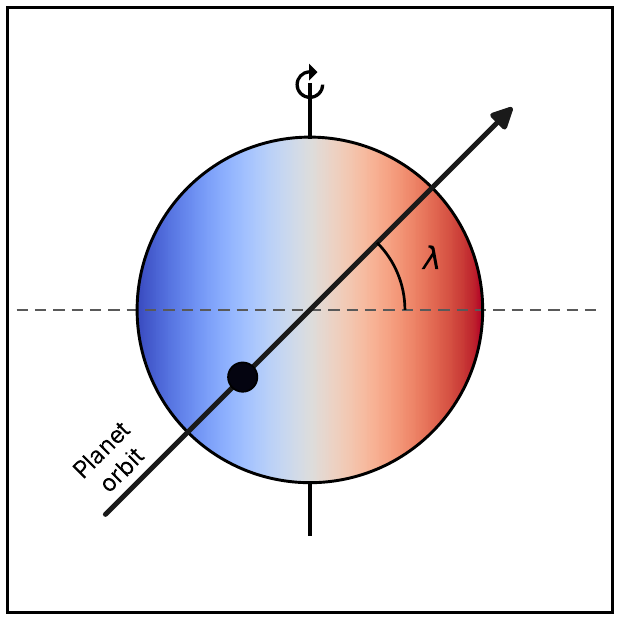}
	\caption{\textbf{Schematic of the sky-projected orbital tilt $\lambda$.} The stellar disk is shaded by the line-of-sight Doppler velocity produced by stellar rotation (blue: the approaching, blueshifted limb; red: the receding, redshifted limb), split by the sky-projected stellar spin axis (vertical line, with a circular arrow marking the rotation sense at the near pole). The planet transit chord (diagonal line, with an arrowhead marking the direction of orbital motion) crosses the stellar disk at angle $\lambda$ from the stellar equator (dashed). $\lambda = 0^\circ$ corresponds to an orbit aligned with the stellar equator and $\lambda = 90^\circ$ to a polar orbit.}
	\label{fig:obliquity}
\end{figure}

While it is believed that star-planet tidal interactions are capable of realigning the orbits of close-in giant planets with the equators of their host stars \cite{albrecht2012, dawson2014, valsecchi2014, zanazzi2024}, rocky planets are too low in mass to excite significant stellar tides, meaning they would preserve their tilted orbits in perpetuity. Nonetheless, only a few rocky exoplanets have had their orbital tilts measured successfully \cite{hirano2020, brady2023, zhao2023, winn2026}. Sky-projected orbital tilt ($\lambda$) is most often measured through the Rossiter-McLaughlin (RM) effect, or the apparent radial-velocity anomaly produced as a transiting planet sequentially blocks the approaching and receding limbs of a rotating stellar surface \cite{rossiter1924,mclaughlin1924} (Fig.~\ref{fig:obliquity}). Rocky planets are small and obscure only a small fraction of the host star, making their RM signals below the sensitivities of even the most modern radial velocity spectrographs. Because their transits are orders of magnitude deeper than intact rocky planets, disintegrating planets provide a unique opportunity to probe the dynamical histories of these worlds. However, practical limitations have prevented orbital tilt measurements for these systems: the host stars of most known disintegrating planets are faint ($V \gtrsim 15$), precluding highly precise radial velocity observations. 

The recently discovered disintegrating planet BD+05~4868 Ab, which has an estimated mass comparable to the Moon \cite{hon2025}, is the first for which we can overcome this challenge. The host star is roughly five magnitudes brighter than the next brightest disintegrating planet host ($V = 10.16$), making follow-up observations capable of resolving the RM effect feasible.

\subsection*{Results}\label{sec3}

\subsubsection*{Contemporaneous CHEOPS photometry and KPF spectroscopy}

We observed three transits of BD+05~4868~Ab contemporaneously with the Keck Planet Finder (KPF) \cite{gibson2016}, a high-precision optical spectrograph on the Keck~I 10-m telescope, and CHEOPS (CHaracterising ExOPlanet Satellite) \cite{benz2021}, a space-based photometer, on the nights of 2025 July~30, August~13, and August~23 (UT). Each visit yielded 35--58 KPF radial-velocity measurements spanning the transit and a contiguous CHEOPS light curve (Methods).

Contemporaneous observations were essential for this measurement. The orbit of the disintegrating planet is thought to have an impact parameter of ($b \lesssim0.1$), making the orbit nearly perfectly edge-on \cite{hon2025}. This geometry introduces a degeneracy between $\lambda$, the projected stellar rotation velocity ($v \sin{i}$), and the instantaneous transit depth. Because the depths of the transits of BD+05~4868~Ab are known vary stochastically by a factor of 2 on timescales of days, it is impossible to interpret the amplitude of a given RM signal as the result of the changing tail opacity or the geometry of the system. By observing with both facilities at the same epochs we constrain the transit shape, and hence the RM template, and the velocity anomaly self-consistently at each visit within a single joint model (Methods).

\subsubsection*{An aligned orbit}

We model the KPF velocities and CHEOPS photometry jointly, representing the dust tail as a swarm of 2500 test particles trailing and leading the solid core (which has a negligibly small size), with an independently fit, asymmetric opacity profile at each visit (Methods). The RM signal is computed with the analytic formalism of  \citet{hirano2011}, evaluated directly at every likelihood call, self-consistently linking the photometric transit shape to the spectroscopic waveform at each epoch. Our adopted model allows the radius ratio to float at each epoch in order to allow for changes in tail structure and includes a convective-blueshift term following \citet{shporerbrown2011}. Our adopted fit yields
$\lambda = 14^\circ$$^{+22}_{-23}$. The 95\% confidence interval on the projected tilt is $-25^\circ < \lambda < +50^\circ$; polar and retrograde orbits are therefore excluded with high confidence. Posterior medians and confidence intervals for all free parameters are given in Extended Data Table~\ref{tab:posteriors}.

\begin{figure}[p]
	\centering
	\includegraphics[width=\textwidth]{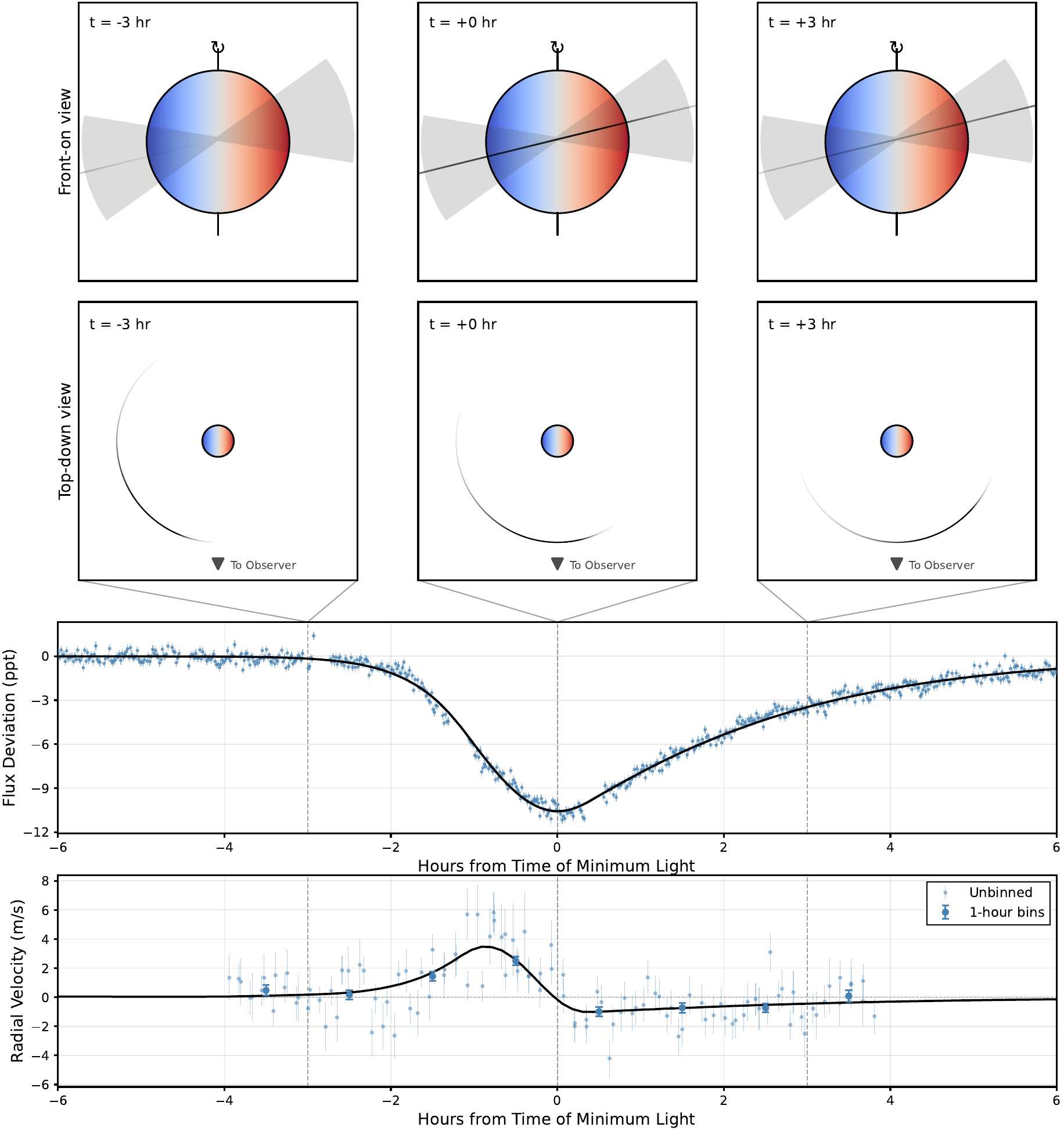}
	\caption{\textbf{Isolating the Rossiter-McLaughlin signal.}
	(\textbf{Top row}) The system as seen by the observer at $t = -3$, $0$ and
	$+3$~hr from the time of minimum light, the epochs marked by dashed lines in the panels below. The stellar disk is shaded by the rotational velocity (blue: approaching; red: receding). The planet and dust tail are drawn in black at the best-fit radius ratio, with opacity tracing the fitted opacity profile; the grey wedge spans the 16th--84th percentile range of $\lambda$. (\textbf{Second row}) The same epochs viewed face-on. (\textbf{Third row}) The deepest of the three CHEOPS transits (visit~2) with the adopted best-fit model (black). (\textbf{Bottom row}) KPF radial velocities from all three visits, folded onto a common time axis and scaled by the transit-depth ratio to correct for the variable opacity, shown unbinned (light) and in 1-hour bins (dark), with the folded best-fit model overlaid (black).}
	\label{fig:folded}
\end{figure}

The opacity of the tail, and hence the transit depth and the amplitude of the resulting anomaly, varies from visit to visit. In Figure~\ref{fig:folded}, we fold the velocities from all three visits onto a common time axis after scaling each visit by the measured CHEOPS transit depth, such that the RM amplitudes are consistent. The folded, depth-corrected data show a clear, coherent anomaly tracking the folded best-fit model. The detected RM signal has an amplitude of only a few meters per second, ranking it among the smallest RM signal detections.

\subsubsection*{Robustness to modeling choices}

There are several unknowns about this system, including the actual size of the tail and the convective properties of the host star, which can introduce a systematic blueshift in absorption lines. To determine if these factors impact the measured value of $\lambda$, we tested two additional models where we (1) fixed the size of the dust tail to 10\% of the stellar radius, and (2) neglected the effects of convective blueshift. The former model yielded $\lambda = 19^\circ$$^{+24}_{-30}$ and the latter yielded $\lambda = 8^\circ$$^{+24}_{-26}$. All three models agree within $1\sigma$ uncertainties and are individually consistent with star-planet alignment ($\lambda = 0$) at the $1 \sigma$ level; none supports a substantially misaligned, polar or retrograde orbit. The agreement of the fixed-radius model demonstrates that the size of the dust tail cannot be meaningfully constrained by the data; tail size and opacity are completely degenerate. The agreement of the convective-blueshift-free model demonstrates that convective blueshift cannot be precisely constrained for the host star. In either case, the impact of convective blueshift is expected to be relatively small for K-type hosts compared to G-type stars \cite{liebing2021}. Our adopted model is favored over the other two models by $\Delta \ln \mathcal{Z} \approx 7.89$ and $\Delta \ln \mathcal{Z} \approx 2.69$, respectively.

\subsection*{Discussion}\label{sec4}

BD+05~4868~Ab is the first disintegrating planet and the lowest-mass exoplanet with a measured orbital tilt, and it is consistent with being aligned with the stellar equator. This measurement allows us to place new constraints the origins of these exotic planets.

Orbits that are aligned with the stellar equator are the predicted outcome of relatively quiescent origin scenarios: formation in situ from solids already concentrated near the protoplanetary disk inner edge \cite{chianglaughlin2013,hansen2012}; migration through the protoplanetary disk to the magnetospheric truncation radius \cite{lin1996,kley2012,baruteau2014}; the dynamical rearrangement that follows the late breaking of a resonant chain \cite{izidoro2017,izidoro2021,choksi2026}; low-eccentricity secular migration, in which tides raised in the planet drain orbital energy while exterior companions continually replenish a small eccentricity \cite{leechiang2017,pulai2019}; and the obliquity-tide runaway, in which a planet held in a secular spin-orbit resonance by an exterior companion bleeds orbital energy through tides raised in its own interior \cite{fabrycky2007cassini,millholland2020}. Each predicts $\lambda$ of $<20^\circ$, consistent with our measurement for BD+05~4868~Ab.

Orbits that are highly misaligned with the stellar equator can be produced by two categories of processes: primordial disk misalignment combined with one of the quiescent mechanisms listed above, or dynamical excitation combined with high-eccentricity migration. In the former category, the protoplanetary disk is torqued by stellar companions \cite{bate2010,batygin2012} or by magnetic coupling between the young star and its disk \cite{lai2011,spalding2014,spalding2015}, resulting in planet orbits that are tilted despite a lack of dynamical excitation. Recent observations suggest that up to one third of disks are primordially misaligned with the equators of their stars \cite{biddle2025}, making this scenario a plausible cause for many of the tilted exoplanet orbits we know of today. The possibility of a primordial misalignment caused by a stellar binary is particularly relevant in the BD+05~4868 system, which has an M dwarf companion with a projected separation of 130~au from the primary star \cite{hon2025}. In the latter category, the orbit of the planet is dynamically excited to a highly eccentric and tilted orientation, after which tides excited in the planet cause the orbit to circularize and shrink but leave it misaligned with the stellar equator. There are several process that can instigate this initial excitation: planet-planet scattering excites eccentricities and inclinations until the surviving orbit is tidally captured, yielding prograde and retrograde geometries in comparable numbers \cite{rasioford1996,chatterjee2008,nagasawa2008,fordrasio2008,beauge2012}; secular chaos diffuses the inner orbit eccentricity and inclination over gigayears and characteristically delivers planets with $\lambda$ of tens of degrees \cite{wulithwick2011,teyssandier2019,petrovich2019}; von Zeipel-Lidov-Kozai cycles driven by an outer giant planet or a bound stellar companion carry the orbit through large mutual inclinations, concentrating the survivors near polar geometries with a substantial retrograde fraction \cite{kozai1962,lidov1962,wumurray2003,fabryckytremaine2007,petrovich2015a,petrovich2015b,naoz2016}. Our measurement rules out the orbital tilting predicted by the primordial misalignment and high-eccentricity migration scenarios, meaning these processes are unlikely to have occurred in the BD+05~4868 system.

\begin{figure}[p]
	\centering
	\includegraphics[width=\textwidth]{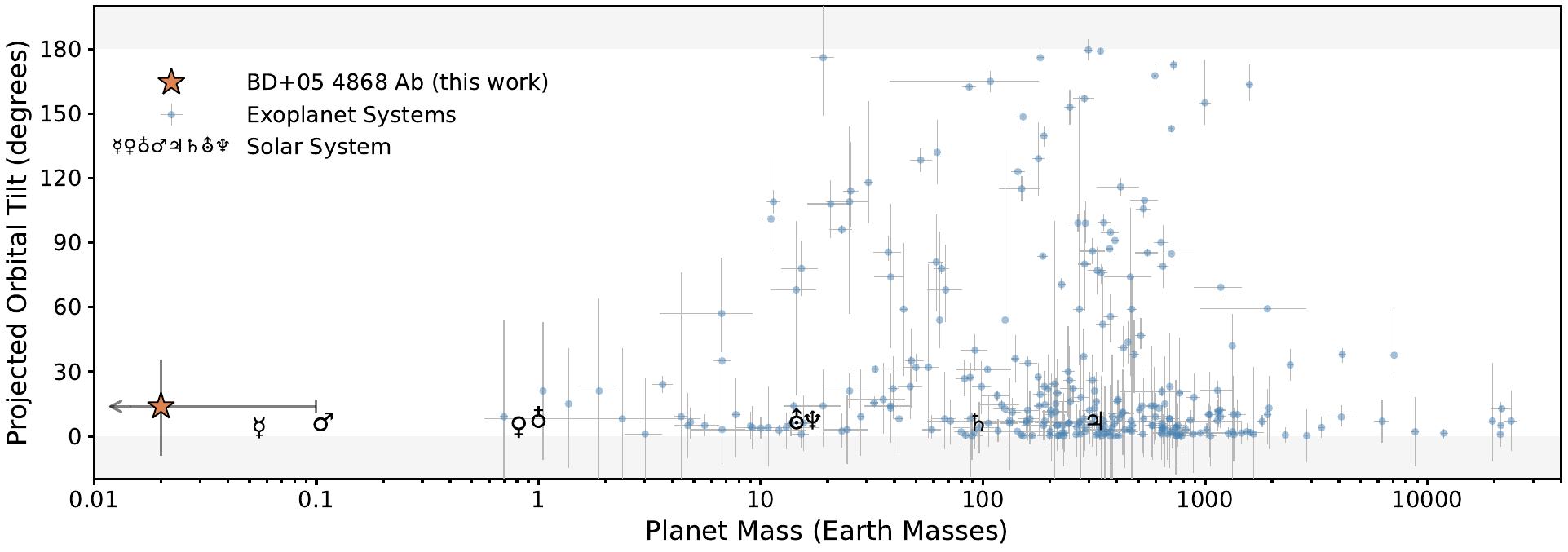}
	\caption{\textbf{BD+05~4868~Ab is the lowest-mass exoplanet with a measured orbital tilt.} BD+05~4868~Ab (star) in the context of planet mass versus projected  orbital tilt $|\lambda|$, alongside every system with a measured tilt in the TEPCat catalog (grey circles; $N = 289$) \cite{southworth2026}. The star marks the fiducial mass of $0.02~M_{\oplus}$ inferred from the mass-loss modeling \cite{hon2025}; because this mass is not measured dynamically, the horizontal error bar spans the range allowed by the requirement that a dust-driven wind escape the body at all, which bounds the mass above at $\sim$$0.1~M_\oplus$ \cite{perezbecker2013}. The vertical error bar gives the 16th-84th percentile interval on $|\lambda|$ from our measurement. Solar-system planets are shown for reference using their astronomical symbols, plotted at their actual orbital inclination relative to the Solar equator.}
	\label{fig:context}
\end{figure}

Our measurement is broadly consistent with the measured orbital tilts of other rocky planets around main-sequence stars, hinting that they are likely delivered by the same adiabatic processes (Fig.~\ref{fig:context}). Observations of three Earth-sized planets in the TRAPPIST-1 system revealed $\lambda = 19^\circ$ $^{+13}_{-15}$ and a three-dimensional tilt of $\psi = 23^\circ$ $^{+17}_{-14}$, consistent with alignment \cite{hirano2020,brady2023}. 55~Cancri~e, a $1.9~R_\oplus$ super-Earth, is known to be aligned with $\lambda = 10^\circ$ $^{+17}_{-20}$ \cite{bourrierhebrard2014, zhao2023}. A recent analysis of HD~3167~b showed that the super-Earth and its outer sub-Neptune companion are likely on coplanar orbits that are misaligned with the stellar equator, with $\lambda \approx -66^\circ$ \cite{bourrier2021, winn2026}, suggestive of primordial disk misalignment followed by quiescent orbital evolution. The orbital tilts of other rocky planets have been inferred based on those of larger planets in their systems, under the assumption of orbital coplanarity \cite{dai2018}, and generally favor alignment \cite{sanchisojeda2015b,teng2025}. Orbital tilts for small planets have also been inferred to be small at the population-level using analyses of the stellar $v\sin i_\star$ \cite{winn2017,louden2021}. Lastly, observations of sub-Neptune-size planets in compact multi-planet systems, which are thought to share similar formation mechanisms with rocky planets, have been found to be aligned at high significance \cite{albrecht2013,polanski2025,handley2026}.

Independently of its dynamical implications, this measurement extends the orbital tilt sample into a new regime of mass. With a fiducial mass of $\sim$$0.02~M_\oplus$ \cite{hon2025}, BD+05~4868~Ab is the lowest-mass exoplanet with a measured orbital tilt by a wide margin (Fig.~\ref{fig:context}): it is a factor of $\sim$35 less massive than the lowest-mass system previously measured, and roughly four orders of magnitude below the giant-planet-dominated bulk of the sample. Because disintegrating planets are among the only sub-Neptune-mass exoplanets whose masses can be inferred independently directly from their light curves, they offer a rare route into the regime of Mercury, Pluto and the Galilean moons in other planetary systems.

Repeating this measurement for other systems is the most direct way to establish whether alignment is characteristic of the class of planets or particular to BD+05~4868~Ab. Although only four disintegrating planets are known, there may be many more lurking in existing TESS data. Three of the four known systems were discovered in Kepler and K2 data, which only searched for transiting planets around $\sim 500,000$ stars. TESS, on the other hand, has observed more than $10,000,000$ stars with $V < 14$ for planetary signals \cite{huang2020I, huang2020II}. If the statistics from Kepler/K2 hold for the broader galactic stellar population, there could be several dozen disintegrating planets waiting to be discovered in TESS data with relatively bright host stars that are amenable to ground-based observations. The upcoming ESA PLATO mission, which is planned to perform years-long stares in search for transiting planets with a higher photometric precision than TESS \cite{rauer2025}, will likely expand this sample further.

\clearpage
\newpage

\clearpage
\newpage

\section{Methods}

\subsection*{CHEOPS observations and data reduction}

\begin{figure}[p]
	\centering
	\includegraphics[width=\textwidth]{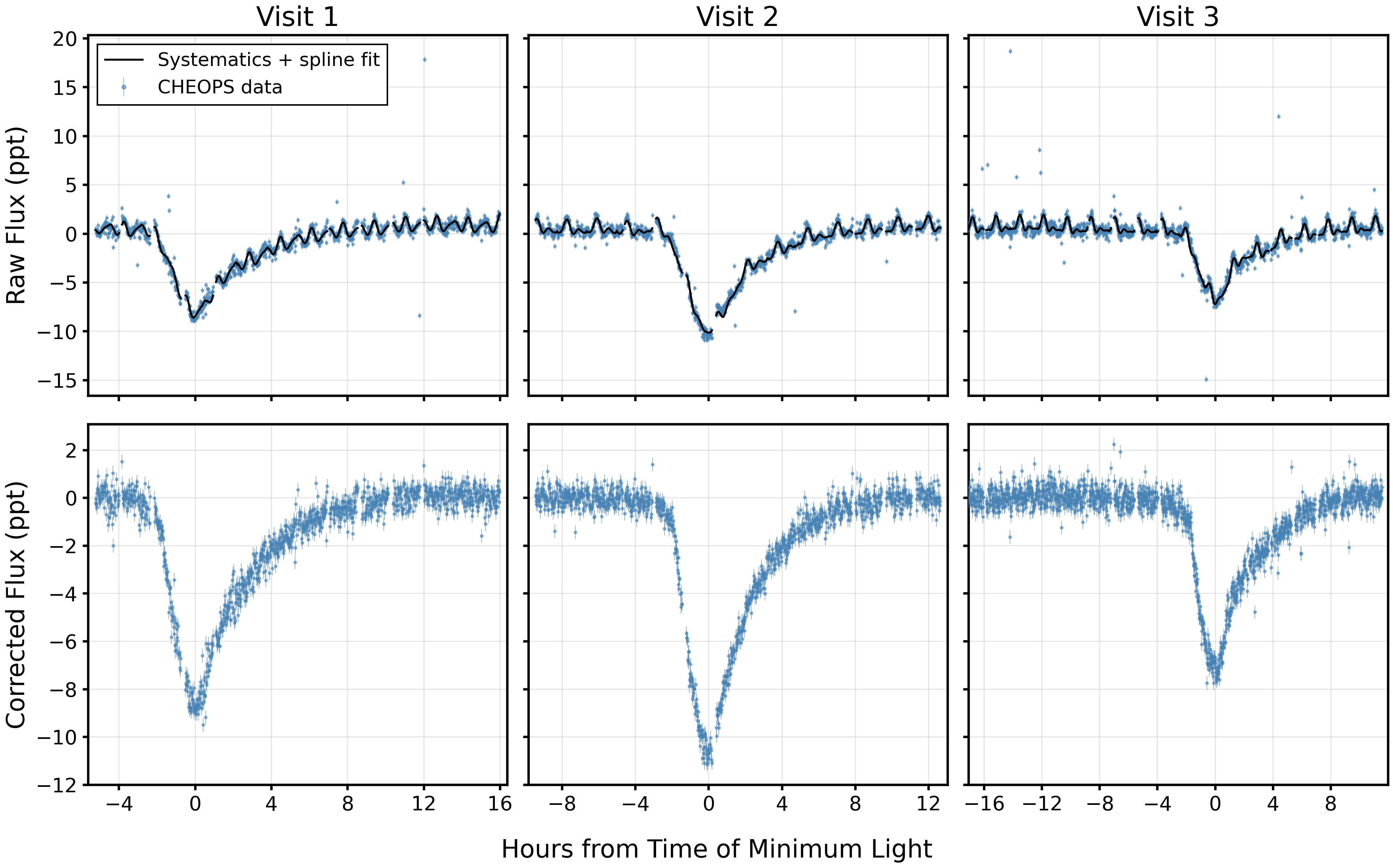}
	\caption{\textbf{Reduction of the three CHEOPS visits.} (\textbf{Top}) Median-normalized CHEOPS photometry (blue) with the best-fit linear systematics model plus flexible cubic B-spline (black), fit simultaneously. All data are shown, including the points subsequently rejected as outliers. (\textbf{Bottom}) The corrected light curves used in the joint fit, with the systematics model and out-of-transit baseline removed and outliers rejected. For display, the visit~3 light curve is shifted upward by 0.25~ppt so that its out-of-transit baseline lies at zero; a constant offset does not affect the joint fit, which includes a free flux offset for each visit. Visit~3 spanned two consecutive transits; only the second (visit~3b), which is used in the joint fit, is shown, although the systematics model was fit to the full visit.}
	\label{fig:cheops_reduction}
\end{figure}

We reduced the CHEOPS \cite{benz2021,fortier2024} default-aperture (\texttt{SCI\_COR}) Data Reduction Pipeline \cite{hoyer2020} light curves for each visit, retaining only points flagged \texttt{STATUS\,=\,0} and applying an additional rolling $5\sigma$ clip on 20 equal-duration segments per visit to reject residual outliers (which amounted to $<1\%$ of points removed per visit). Flux and its uncertainty were normalized by the visit's median out-of-transit count rate. We modeled the instrumental systematics as a linear combination of a constant offset, a linear trend in time, the mean-subtracted background count rate, and roll-angle harmonics up to third order ($\cos k\theta_{\rm roll}$, $\sin k\theta_{\rm roll}$ for $k=1,2,3$); this combination was selected by leave-one-out cross-validation (LOO-CV, computed from the weighted-least-squares hat matrix diagonal \cite{vehtari2015}) among candidate regressor sets. To avoid biasing the systematics fit against the astrophysical (transit plus dust-tail) signal, we fit this linear systematics model simultaneously with a flexible cubic B-spline component in time, whose interior-knot count is also chosen by LOO-CV (14, 13, and 30 knots for visits~1, 2, and~3; note that visit~3 is roughly twice as long as the others) and absorbs the transit and dust-tail shape so the linear regressors are not forced to fit it. After removing the best-fit systematics model, we fit and removed an additional linear out-of-transit baseline, anchoring the pre- and post-transit flux to unity. Finally, we rejected outliers with a single-pass $3\sigma$ clip on the residuals from the best-fit systematics-plus-spline model, removing 7, 9, and 22 points from visits~1, 2, and~3, respectively. Extended Data Fig.~\ref{fig:cheops_reduction} shows the raw photometry with the best-fit systematics-plus-spline model, and the resulting corrected light curves. After outlier rejection, these have residual RMS scatter of 426, 383, and 427~ppm for visits~1, 2, and 3, respectively. The resulting light curves used in the joint fit described below.

\subsection*{KPF observations and data reduction}

We used the standard KPF \cite{gibson2016,gibson2018,gibson2020,gibson2024} Data Reduction Pipeline \cite{gibson2024} Level-2 (L2) cross-correlation function (CCF) products for each science exposure (450~s integrations). For each exposure we subtracted the simultaneous calibration-fiber CCF radial velocity (the instrumental drift measured from the wavelength-reference fiber illuminated during the same exposure) from the science-fiber CCF radial velocity, adding the two formal uncertainties in quadrature; the calibration-fiber correction (median uncertainty $\sim$0.07-0.13~m\,s$^{-1}$) is negligible next to the $\sim$1.1~m\,s$^{-1}$ median photon-limited precision of the science velocities. We then median-subtracted each night's time series so that each visit's velocities are centered near zero before the joint fit, which fits an independent systemic-velocity offset and linear trend per visit to absorb any residual, non-Keplerian drift.

\subsection*{Unistellar eVscope observations and data reduction}

Simultaneously with CHEOPS and KPF, we employed observers from the SETI Institute \& Unistellar Citizen Science Network (UCSN) to observe BD+05 4868Ab the nights of 2025 July~30, August~13, and August~23, as well as during an additional transit occurring 2025 August~22. Over these four nights, UCSN observers from 14 countries collected 129 datasets, providing nearly 100 hours of transit coverage.

The UCSN is a global network of community and professional astronomers using digital telescopes called Unistellar eVscopes, Newtonian reflectors equipped with SONY CMOS IMX224 or IMX347 sensors \cite{marchis2020}. These 11.4-cm aperture telescopes are operated via a mobile application and obtain transit data under the auspices of the UCSN Exoplanet Transits Program \cite{o2023unistellar}. For a review of how UCSN transit data is processed and differential photometry is performed, see \citet{sgro2024}. 

Many UCSN datasets were subject to air mass trends and a lack of out-of-transit baseline data due to the length of the combined planet and dust-tail transit. To account for these effects, we adopted the phase-folded TESS transit model of BD+05 4868Ab from \citet{hon2025}, which we interpolated over the observation times of each ground-based dataset to obtain an expected normalized flux $F_{exp}$. To correct for airmass, we consider ${F_{obs}(t) = C*F_{exp}(t)*e^{-kX(t)}}$, where C is a multiplicative constant, k is the atmospheric extinction coefficient, X is airmass, and $F_{obs}$ is the untreated observed flux. The parameters C and k were fitted independently for each dataset and subsequently used to detrend and normalize the corresponding lightcurve. Although this approach relies on the interpolated TESS model to constrain the expected transit shape, we find that the procedure does not artificially introduce spurious transit signals in other test datasets where a transit is not detected or expected. 

We did not include the UCSN photometry in our joint analysis described below and rather use it as an independent check for variable transit depth. More importantly, by comparing these observations to our CHEOPS observations, we can assess whether ground-based observations acquired with an array of small telescopes can reliably recover the true transit depths of disintegrating planets. As we discussed previously, accurately recovering these depths is important for interpreting the corresponding RM signals in the radial velocity data. To obtain the transit depth, we consider the asymmetrical shape caused by the leading and trailing dust tails and fit a simple skewed gaussian to each transit's complete dataset weighted by the inverse variance of the individual flux measurements. We then employed Monte Carlo sampling of the fitted gaussian to estimate the transit depth, time of minimum light, and the associated errors. The sample median and the 68\% confidence intervals are presented as the following fractional depths and uncertainties for each observing window in ppt: 2025-07-30, depth = 5.4 $\pm$ 0.4; 2025-08-13, depth =  10.0 $\pm$ 0.6; 2025-08-22, depth = 8.8 $\pm$ 0.3; 2025-08-23, depth = 12.2 (+1.1 / -1.2). These depths are inconsistent with the depths found in our CHEOPS data at the $1 \sigma$ level, which demonstrates the necessity of precise, space-based photometry for this analysis.

\subsection*{Joint photometry and radial-velocity analysis}

\begin{figure}[p]
	\centering
	\includegraphics[width=\textwidth]{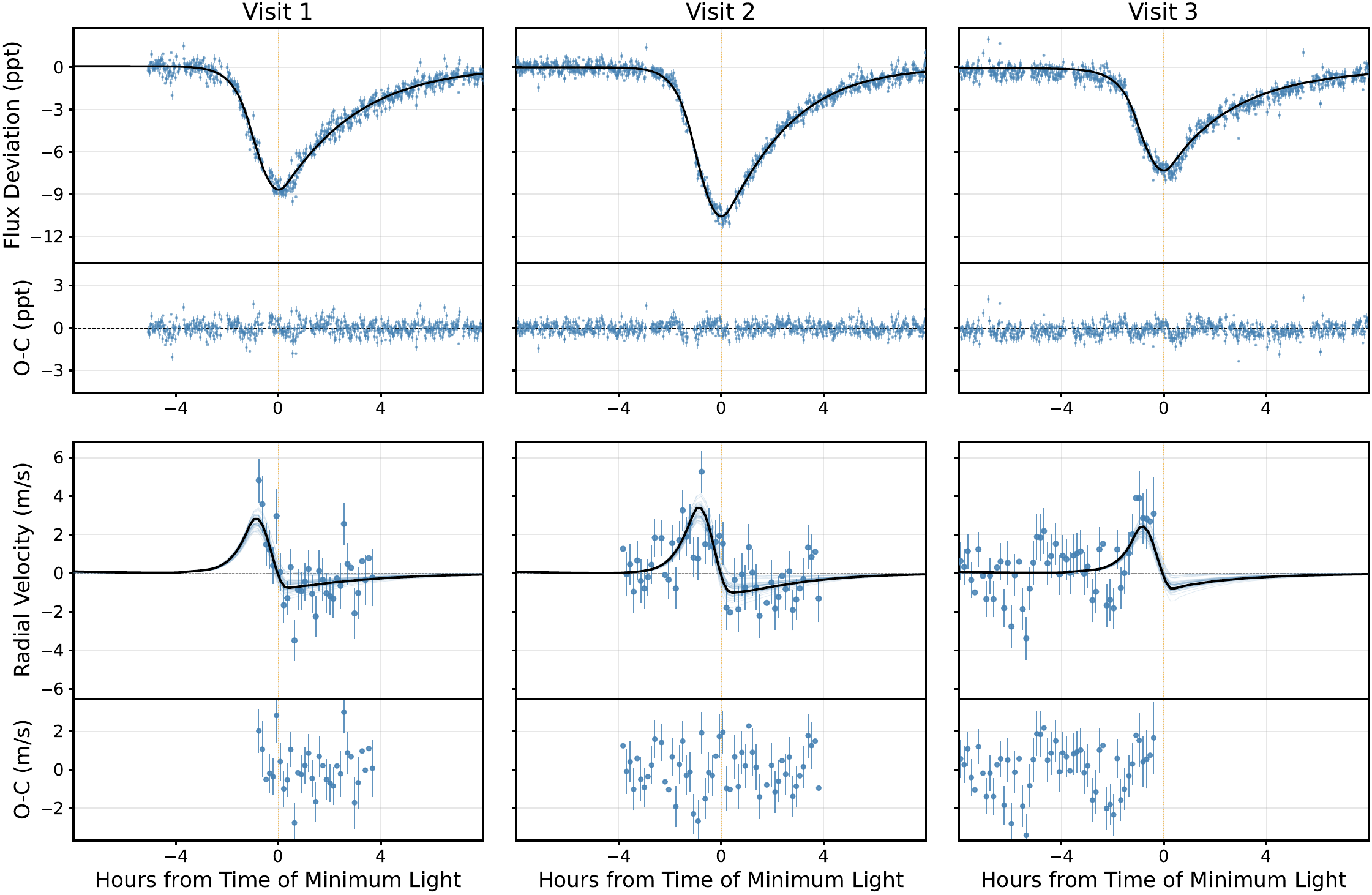}
	\caption{\textbf{Contemporaneous CHEOPS photometry and KPF radial velocities, jointly fit.} CHEOPS photometry (top, with residuals below) and KPF radial velocities (bottom, with residuals below) for the three visits, with the joint best-fit model (black, with posterior draws) overlaid. Both the transit depth/shape and the RM waveform vary from visit to visit, tracking the same variable, comet-like dust tail.}
	\label{fig:combined}
\end{figure}

We modeled the three simultaneous CHEOPS+KPF visits (2025 July~30, August~13, and August~23) with a single, self-consistent joint model of the CHEOPS photometry and the KPF Rossiter-McLaughlin (RM) signal, in which the orbit and dust-tail geometry are shared between the two data sets at every evaluation of the likelihood. Fig.~\ref{fig:combined} shows the CHEOPS and KPF data from each visit, along with our best-fit model. We describe this model below.

\subsubsection*{Dust-tail model}

Because the transiting planet is not a solid body, but rather an extended body with an opacity that varies with distance from the planetary core, standard RM models cannot be used to fit our data. We represented the comet-like dust tail as a swarm of $N=2500$ point-like test particles co-orbiting with the solid planetary core (particle index~0). In our fit, we fixed the period and scaled semimajor axis ($P = 1.271869$~d, $a/R_\star = 6.4$), which are precisely constrained from the TESS data \cite{hon2025}. 1500 of the test particles trail the core at 0.5-minute intervals (extending 12.5~hr behind the core) and 1000 lead it at the same cadence (extending 8.3~hr ahead). Each particle $i$ carries a time-independent opacity weight drawn from a two-sided, power-law-exponential profile with a shared shape exponent $g$ but independent trailing ($A_f$, $\tau_f$) and leading ($A_b$, $\tau_b$) amplitude and $e$-folding-timescale parameters, fit independently at each visit:
\[
	\mathrm{op}_i = \begin{cases}
		A_f \exp\!\left[-\left(i\,\Delta t/\tau_f\right)^g\right], & \text{trailing particles}\\
		A_b \exp\!\left[-\left(i\,\Delta t/\tau_b\right)^g\right], & \text{leading particles,}
	\end{cases}
\]
with $\Delta t = 0.5$~min. This same per-particle opacity weighting is used to build both the CHEOPS transit model and the KPF RM model below, so that a single dust-tail geometry self-consistently sets the shape of the photometric transit and the amplitude and shape of the spectroscopic anomaly it produces.

\subsubsection*{CHEOPS transit model}

Each active particle (opacity $>10^{-6}$) contributes a small, time-shifted transit computed with \texttt{pytransit}'s \cite{parviainen2015} quadratic-limb-darkened \texttt{QuadraticModel} (with CHEOPS-bandpass coefficients $u_1=0.6647$, $u_2=0.0824$) \cite{claret2021}, evaluated once on a dense grid in transit phase and then interpolated and summed across all active particles, weighted by opacity, to build the composite dust-tail light curve for each visit. A per-visit constant flux offset and log-flux-jitter term absorb any residual normalization mismatch and additional white noise beyond the propagated CHEOPS photometric uncertainties.

\subsubsection*{Rossiter-McLaughlin model}

We computed the RM anomaly using the analytic broadening-kernel formalism of Hirano et al. \cite{hirano2011}, with fixed spectral-line parameters appropriate for the KPF bandpass and the host star's properties (an empirical macroturbulence-versus-$T_{\rm eff}$ calibration, a microturbulence of 0.7~km\,s$^{-1}$, and an assumed instrumental resolving power $R\approx95{,}000$) and quadratic limb-darkening coefficients for the KPF bandpass from ExoTiC-LD \cite{grantwakeford2024} (MPS1 grid; $T_{\rm eff}=4617$~K, $\log g = 4.61$, $\mathrm{[Fe/H]}=-0.07$; 445-870~nm). Differential rotation was neglected in our fit, as it generally cannot be meaningfully constrained with small RM signals. The total RM signal is the opacity-weighted sum of RM signals over all active particles. Our adopted model additionally includes a convective-blueshift (CB) term following Shporer \& Brown \cite{shporerbrown2011}. Lastly, a per-visit systemic-velocity offset, linear trend, and RV jitter (added in quadrature to the propagated KPF uncertainties) were added to the KPF model.

\subsection*{Likelihood evaluation}

All three visits are fit simultaneously under a single Gaussian likelihood with 40 free parameters. At each likelihood call we evaluate
\begin{equation}
\ln \mathcal{L} = -\frac{1}{2} \sum_{k=1}^{3} \sum_{X \in \{\mathrm{ph},\,\mathrm{rv}\}}
\sum_{i=1}^{N_{X,k}} \left[
\frac{\left(d^{X}_{k,i} - m^{X}_{k,i}\right)^{2}}{\sigma^{X\,2}_{k,i} + s^{X\,2}_{k}}
+ \ln\!\left( 2\pi \left[ \sigma^{X\,2}_{k,i} + s^{X\,2}_{k} \right] \right) \right],
\label{eq:loglike}
\end{equation}
where $k$ runs over the three visits, $X$ over the two data types (CHEOPS photometry and KPF velocities), and $i$ over the $N_{X,k}$ measurements in that block. Here $d$ are the data, $m$ the model, $\sigma$ the propagated measurement uncertainties, and $s^{\rm ph}_{k}$ and $s^{\rm rv}_{k}$ the photometric and radial-velocity jitters of visit~$k$, added in quadrature and sampled in $\ln$-space and linearly respectively.

\subsubsection*{Model variants}

We considered three variants of this joint model, differing only in the treatment of the CB term and the dust-tail particle size, and otherwise architecturally identical:
\begin{itemize}
	\item \textbf{Adopted model:} the radius ratio $r_p$ (shared by the core and every tail particle) is a free parameter at each visit, and the CB velocity $v_{cb}$ is free.
	\item \textbf{No CBV model:} identical to the adopted model, but with $v_{cb}$ fixed at zero (the CB term is omitted).
	\item \textbf{Fixed tail radius model:} every tail particle is assigned a fixed size of 10\% of the stellar radius, which is a plausible physical size for the dust grains/clumps responsible for the extinction \cite{hon2025}, and the tail opacity amplitudes $A_f, A_b$ are correspondingly given a wider log-uniform prior to compensate for the $\sim400\times$ larger per-particle cross-section this implies. As in the No-CBV model, this variant omits the CB term.
\end{itemize}

\subsubsection*{Free parameters}

The adopted model has 40 free parameters and the other two variants have 39. Four are shared across all three visits: the sky-projected orbital tilt $\lambda$; the projected stellar rotation velocity $v\sin i_\star$; the transit impact parameter $b$; and, in the adopted model only, the convective-blueshift velocity $v_{cb}$.

Nine parameters describe the CHEOPS photometry and the dust-tail opacity profile at each visit, and are fit independently at each of the three visits because the tail's structure changes from orbit to orbit. These are: a transit-time offset $t_0$ relative to the reference epoch of the visit, which accounts for the epoch-to-epoch shift of the time of minimum light caused by the varying tail asymmetry; the radius ratio $r_p$, shared by every tail particle in the adopted and no-CBV models; the trailing- and leading-tail opacity $e$-folding timescales $\tau_f$ and $\tau_b$, which set how far behind and ahead of the core the tail remains optically significant; the corresponding opacity amplitudes $A_f$ and $A_b$, which set the overall optical depth of each side of the tail; the shared decay exponent $g$, which controls whether the opacity falls off faster (larger $g$) or more slowly (smaller $g$) than a simple exponential; the natural logarithm of an additional CHEOPS flux jitter, $\ln j_{\mathrm{ph}}$, added in quadrature to the propagated photometric uncertainties to absorb any residual correlated noise left by the detrending; and a constant relative flux offset $f_0$, which absorbs small errors in the out-of-transit normalization.

Three further parameters describe the KPF radial velocities at each visit: a systemic-velocity offset $\gamma$, which absorbs the arbitrary zero point left by the per-night median subtraction; a linear velocity trend $\dot{\gamma}$, which absorbs slow, non-Keplerian drifts over a night from stellar activity or uncorrected instrumental systematics; and an RV jitter $\sigma_{\mathrm{RV}}$, added in quadrature to the formal velocity uncertainties. All priors are uniform or log-uniform, and no informative prior is placed on $\lambda$ or $v\sin i_\star$; Extended Data Table~\ref{tab:priors} lists them in full.

\subsubsection*{Sampling}

We sampled the joint posterior of each model with the \texttt{dynesty} \cite{speagle2020} dynamic nested sampler, using multi-ellipsoidal bounding (\texttt{bound="multi"}) and a random-walk proposal (\texttt{sample="rwalk"}). Because a naive prior draw only rarely produces a light curve consistent with the CHEOPS data, we seeded the initial live population by drawing $2\times10^4$ candidate points from the prior in parallel and retaining the 500 with the highest likelihood; we then ran \texttt{dynesty} with an initial 500 live points, a dynamic batch size of 100, an initial stopping tolerance $\mathrm{d}\ln\mathcal{Z}=0.01$, and a cap of $10^5$ iterations, parallelized over 14 workers. Each likelihood evaluation jointly computes the CHEOPS photometric log-likelihood and the KPF RM log-likelihood for all three visits at the current parameter point, so the two data sets are fit simultaneously rather than sequentially. The adopted model finished running in 172.8 hours when parallelized across 14 cores on an Apple M5 chip.

\subsubsection*{Comparison of model variants}

\begin{figure}[p]
	\centering
	\includegraphics[width=\textwidth]{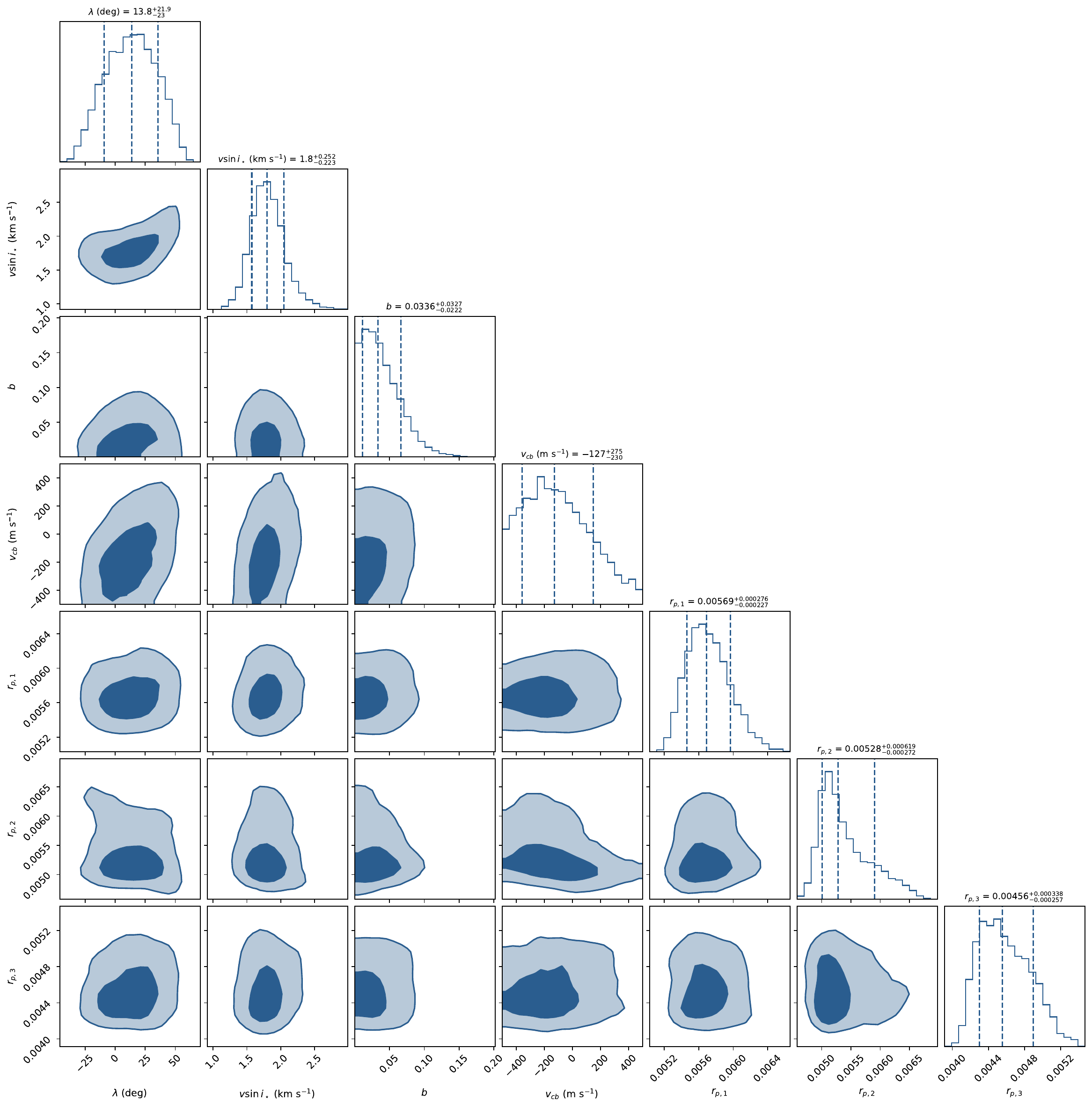}
	\caption{\textbf{Corner plot for the adopted model.} A corner plot showing the posterior distributions for a subset of the parameters in the adopted model.}
	\label{fig:corner_adopted}
\end{figure}

\begin{figure}[p]
	\centering
	\includegraphics[width=\textwidth]{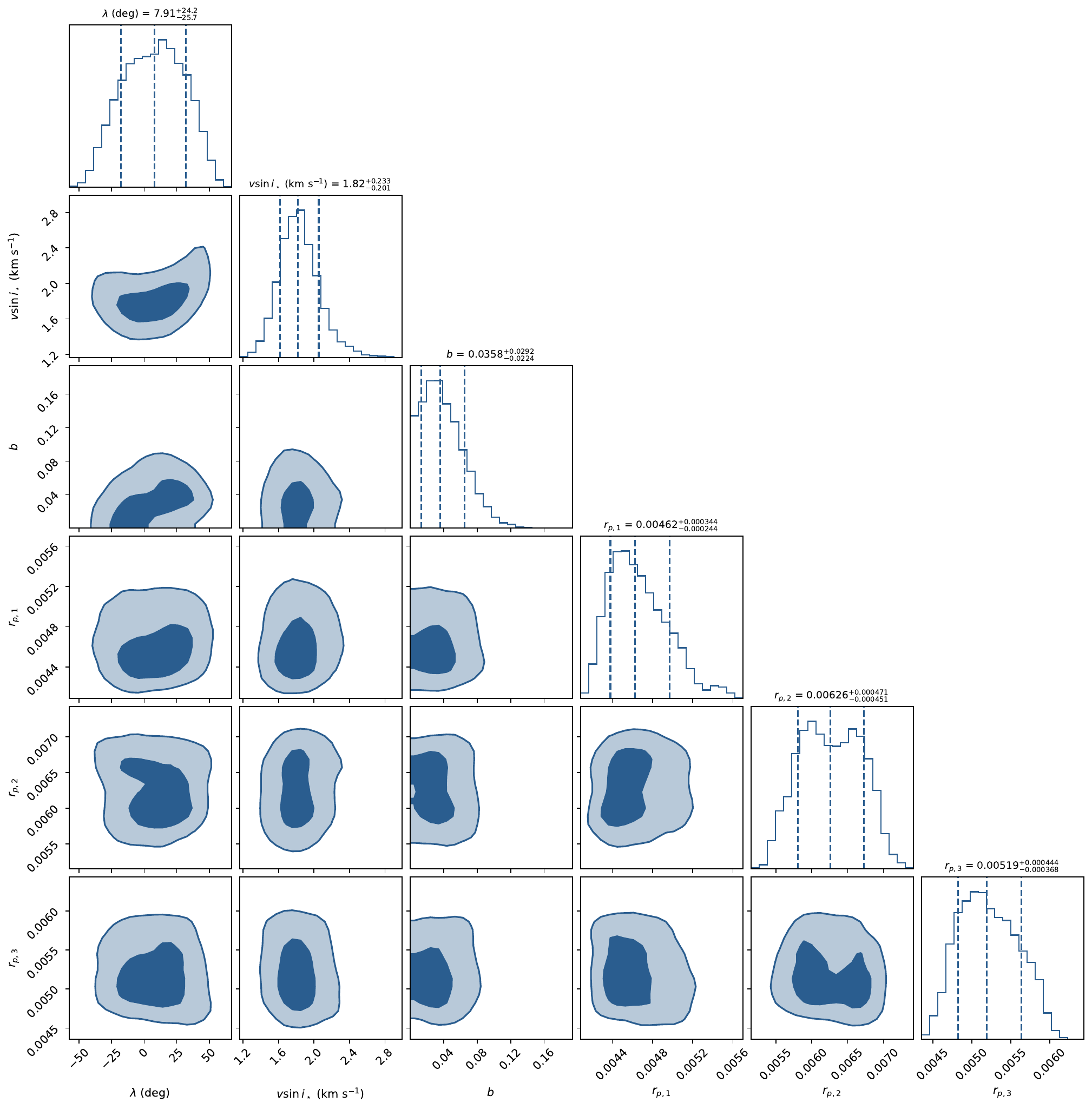}
	\caption{\textbf{Corner plot for the no-CBV model.} A corner plot showing the posterior distributions for a subset of the parameters in the no-CBV model.}
	\label{fig:corner_nocbv}
\end{figure}

\begin{figure}[p]
	\centering
	\includegraphics[width=\textwidth]{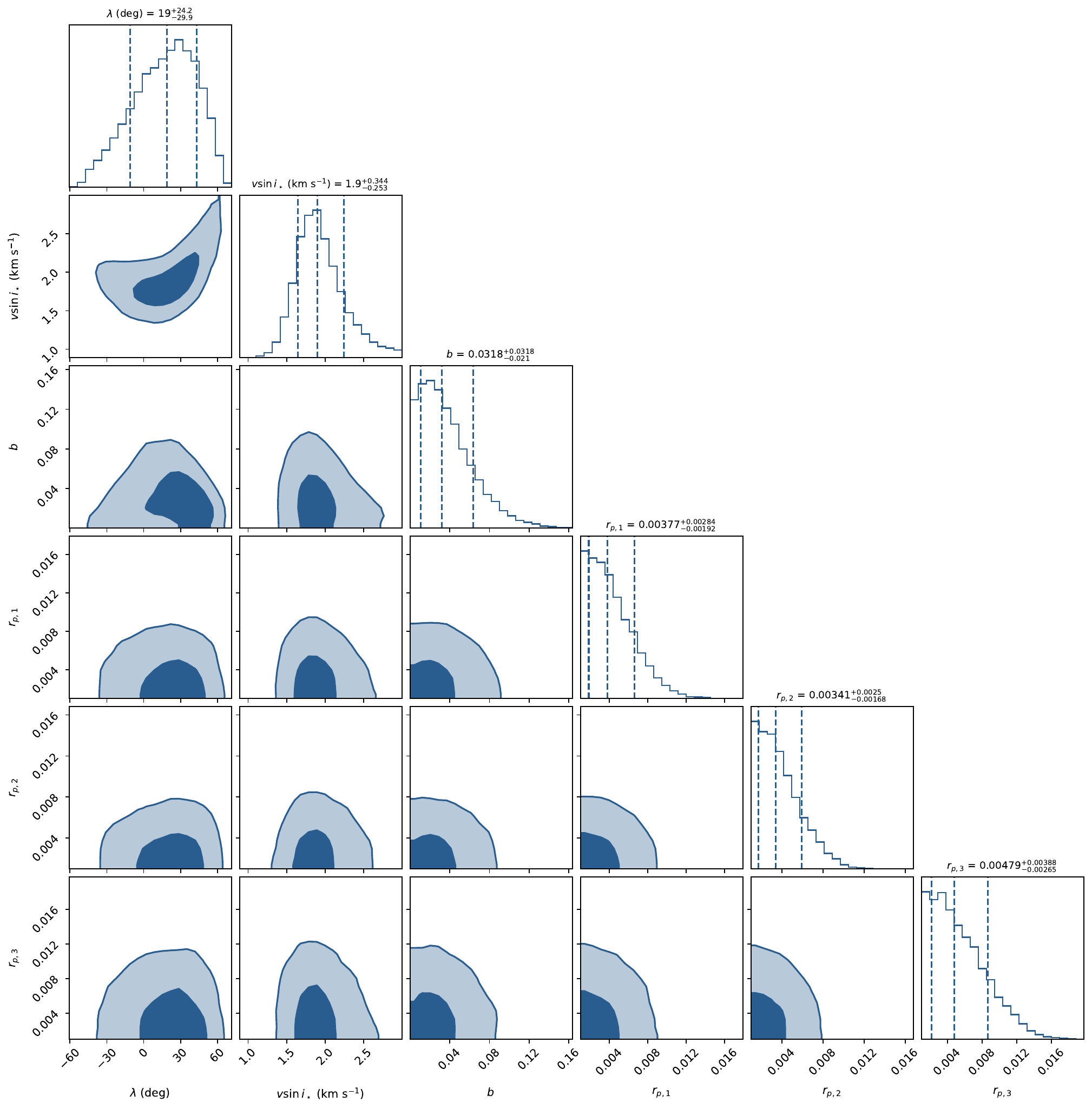}
	\caption{\textbf{Corner plot for the fixed radius model.} A corner plot showing the posterior distributions for a subset of the parameters in the fixed radius model.}
	\label{fig:corner_fixedrad}
\end{figure}

Extended Data Table~\ref{tab:posteriors} gives the marginalized posterior median and 16th/84th-percentile confidence interval for every free parameter in all three variants, together with the Bayesian log-evidence $\ln\mathcal{Z}$. Subsets of the posterior distributions of the free parameters in the three models are also shown in Figures~\ref{fig:corner_adopted}-\ref{fig:corner_fixedrad}. The per-visit dust-tail parameters differ substantially between visits, reflecting the genuine epoch-to-epoch variability of the tail, but are stable across the three model variants. The same is true for the KPF nuisance parameters. The three variants agree on the sign and approximate magnitude of $\lambda$ and are mutually consistent within their $1\sigma$ uncertainties, but differ modestly in evidence: relative to the adopted model, the no-CBV model is disfavored by $\Delta\ln\mathcal{Z}\approx2.7$ and the fixed-tail-radius model by $\Delta\ln\mathcal{Z}\approx7.9$ \cite{kassraftery1995}. We adopt the free-radius, CBV-included model as our fiducial result in the main text on this basis.

\begin{figure}[p]
	\centering
	\includegraphics[width=\textwidth]{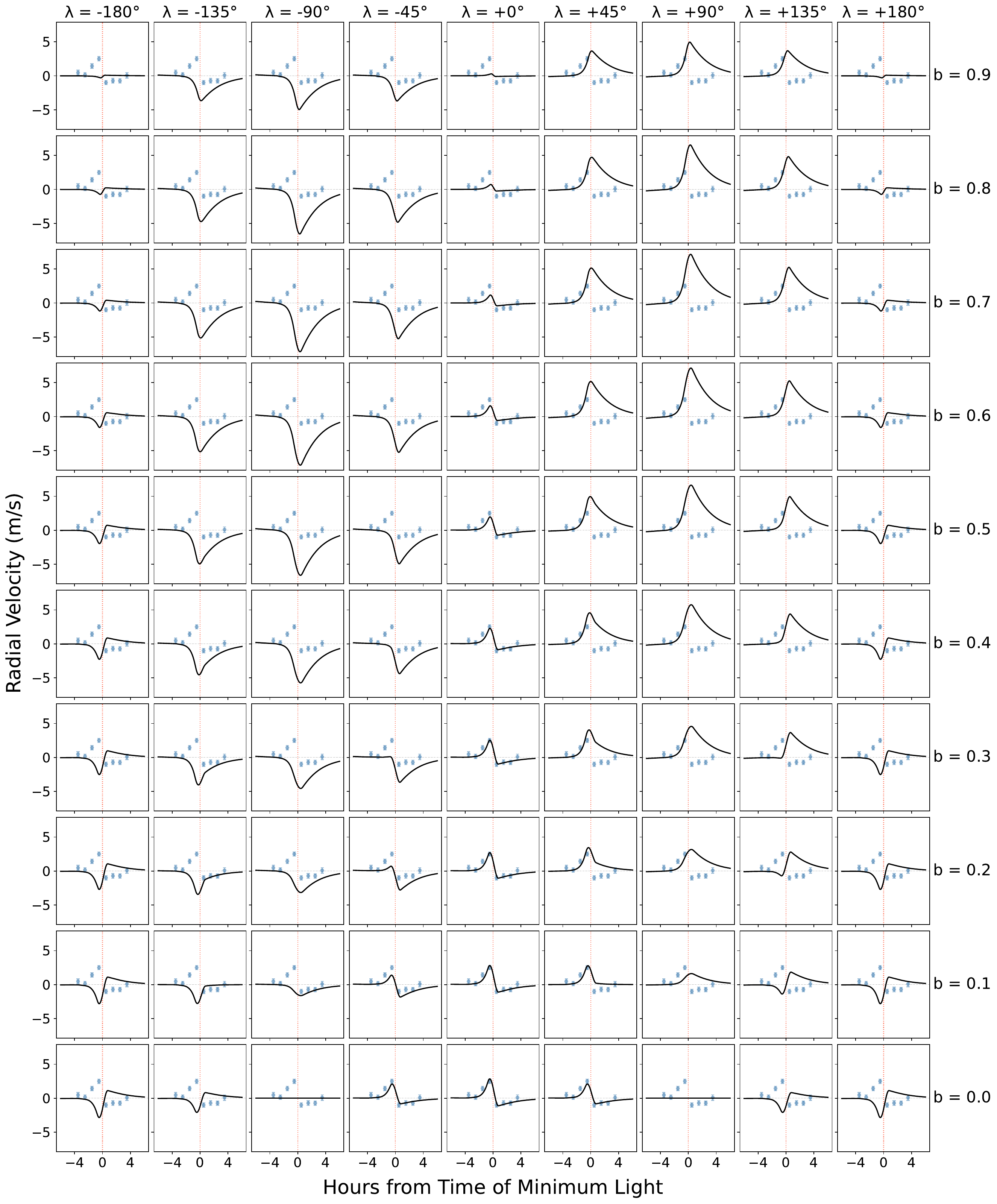}
	\caption{\textbf{Dependence of the Rossiter-McLaughlin signal on impact parameter ($b$) and projected orbital tilt ($\lambda$), compared with the data.} Each panel shows our model (black) evaluated for the labeled combination of $\lambda$ (columns, $-180^\circ$ to $+180^\circ$) and $b$ (rows, 0.0 to 0.9), with $v\sin i_\star$ and the per-visit dust-tail parameters held at their adopted best-fit value. Overplotted on every panel, identical throughout, are the folded, depth-scaled KPF radial velocities in 1-hour bins from the bottom panel of Fig.~\ref{fig:folded} (blue).}
	\label{fig:lambda_b_grid}
\end{figure}

Extended Data Fig.~\ref{fig:lambda_b_grid} illustrates, independent of these fits, how strongly the predicted RM waveform's amplitude, sign, and shape depend on $\lambda$ and $b$ for a system with BD+05~4868~Ab's approximate transit geometry, which motivates why densely time-sampled, simultaneous photometry and spectroscopy are necessary to break the $\lambda$-$b$ degeneracy and correctly recover the spin-orbit angle for a system with as small and variable an RM signal as this one.

\subsection*{Data availability}

The CHEOPS light curves analyzed here are available from the CHEOPS Mission Archive. All data used in this analysis are archived in ref.X (to be added to a publicly accessible repository upon acceptance to journal).

\subsection*{Code availability}

This analysis also uses the publicly available packages \texttt{pytransit} \cite{parviainen2015}, \texttt{ExoTiC-LD} \cite{grantwakeford2024}, and \texttt{dynesty} \cite{speagle2020}.

\subsection*{Acknowledgements}

S.G. was supported by an NSF Astronomy and Astrophysics Postdoctoral Fellowship under award AST-2303922. E.M.V.
acknowledges financial support from the Swiss National Science Foundation
(SNSF) Postdoc Mobility Fellowship under grant no. P500PT\_225456/1. E.G. acknowledges support from NSF Astronomy \& Astrophysics Research Program award 2160927. L.A.S and T.M.E were supported during this work by the NASA Exoplanets Research Program, award number 80NSSC24K0165  The UCSN is also made possible in part by the generous donations of the Gordon and Betty Moore Foundation.

The data presented herein were obtained at the W. M. Keck Observatory, which is operated as a scientific partnership among the California Institute of Technology, the University of California, and the National Aeronautics and Space Administration. The Observatory was made possible by the generous financial support of the W. M. Keck Foundation. Keck Observatory occupies the summit of Maunakea, a place of significant ecological, cultural, and spiritual importance within the indigenous Hawaiian community. We understand and embrace our accountability to Maunakea and the indigenous Hawaiian community, and commit to our role in long-term mutual stewardship. We are most fortunate to have the opportunity to conduct observations from Maunakea. We gratefully acknowledge the efforts and dedication of the Keck Observatory staff for support of KPF and remote observing. This study uses CHEOPS data observed as part of the Discretionary Programme DP PR450027 (PI: Giacalone). We thank Everett Schlawin for his guidance on this CHEOPS proposal.

\subsection*{Author contributions}

S.G. is responsible for initiating this work, collecting the data, performing the analysis, and writing the manuscript. S.G., A.W.H., M.S., H.A.K., and E.G. are responsible for writing the Keck/KPF and CHEOPS proposals that resulted in the data presented here. E.A.M.V. provided guidance for the reduction and analysis of the CHEOPS data. G.J.G., L.B.H., H.I., and K.B. contributed to the framing of the results and aided in the writing of the manuscript. L.A.S., T.M.E., and F.M. were responsible for the scheduling and analysis of the Unistellar eVscope observations and contributed text and figures describing the data. The remaining authors are citizen scientists who collected the Unistellar eVscope observations.

\subsection*{Competing interests}

The authors declare no competing interests.

\begin{figure}[p]
    \centering
    \includegraphics[width=\linewidth]{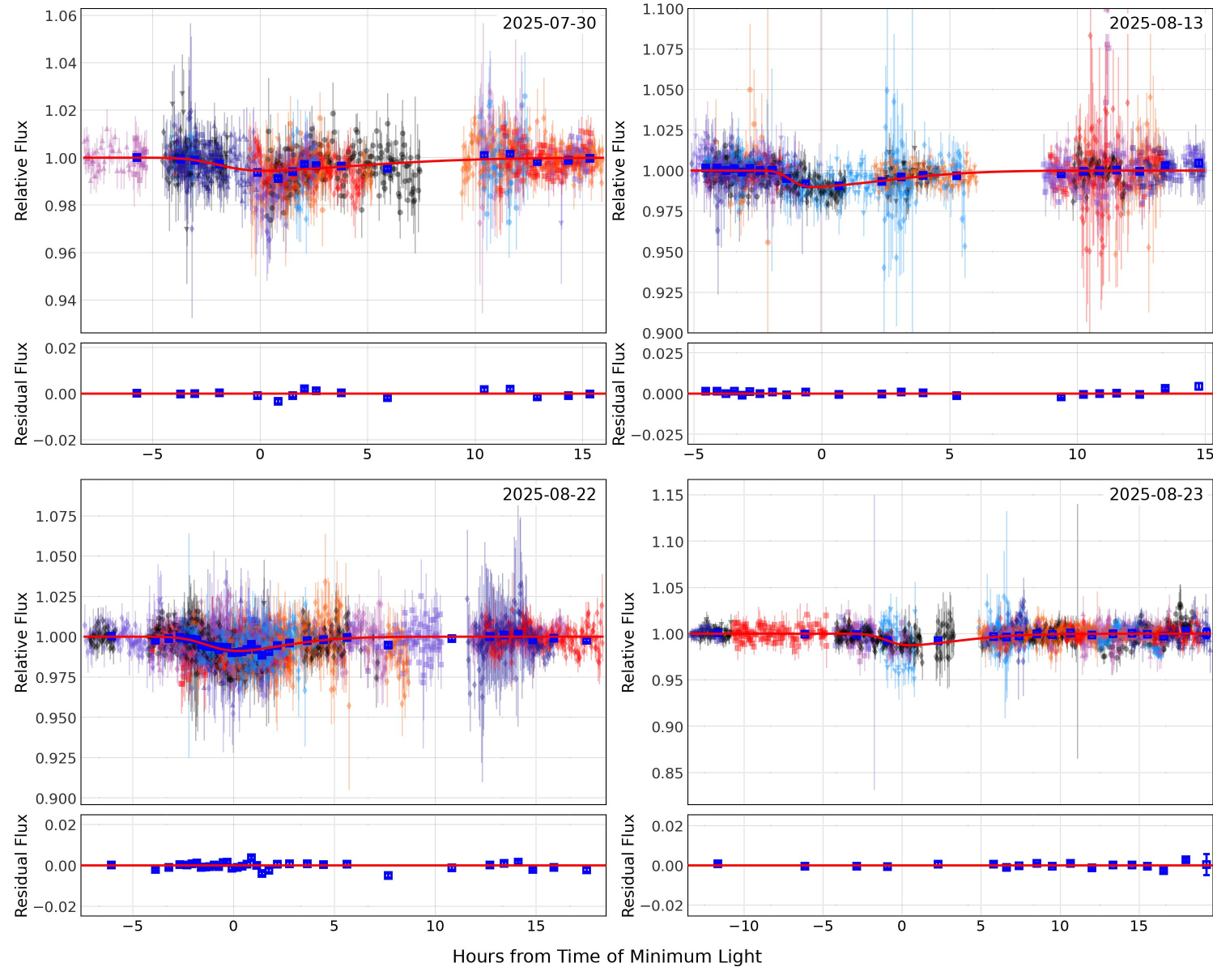}
    \caption{\textbf{Contemporaneous Unistellar eVscope observations.} The three events observed with CHEOPS and KPF (plus an additional event on 2025-08-22) were also observed by the Unistellar Citizen Science Network. Each color indicates a different telescope. The blue squares are the binned data points and the red lines are the best-fit models The data was reduced and fit using the procedure outlined in the Methods section. These data were not used in our joint fit, but provided a way of forecasting the potential of using ground-based, small telescope networks for characterizing disintegrating planet transits. The eVscope observations detected the transits, but the analysis produced depths that are inconsistent with our more precise CHEOPS observations at the $1 \sigma$ level. This highlights the need for precise, space-based observations when characterizing the morphologies of these events.}
    \label{fig:evscope}
\end{figure}

\begin{table}[p]
	\centering
	\caption{\textbf{Prior distributions on the free parameters of the joint CHEOPS+KPF fit.} $\mathcal{U}(a,b)$ denotes a uniform distribution between $a$ and $b$, and $\log\mathcal{U}(a,b)$ a log-uniform distribution. Shared parameters are common to all three visits; the CHEOPS and KPF parameters are fit independently at each visit. Priors are identical across the three model variants except where noted.}
	\label{tab:priors}

	\small
	% \setstretch{1}
	\begin{tabular}{llc}
		\hline
		Parameter & Description & Prior \\
		\hline
		\multicolumn{3}{l}{\textit{Shared}} \\
		$\lambda$ & Sky-projected orbital tilt & $\mathcal{U}(-180, 180)^\circ$ \\
		$v\sin i_\star$ & Projected stellar rotation velocity & $\mathcal{U}(0.1, 3.0)$ km\,s$^{-1}$ \\
		$b$ & Transit impact parameter & $\mathcal{U}(0, 0.5)$ \\
		$v_{cb}$ & Convective-blueshift velocity$^{a}$ & $\mathcal{U}(-500, 500)$ m\,s$^{-1}$ \\
		\hline
		\multicolumn{3}{l}{\textit{CHEOPS photometry and dust tail (each visit)}} \\
		$t_0$ & Transit-time offset from reference epoch & $\mathcal{U}$, visit-specific$^{b}$ \\
		$r_p$ & Radius ratio$^{c}$ & $\mathcal{U}(0.001, 0.020)$ \\
		$\tau_f$ & Trailing-tail opacity $e$-folding time & $\log\mathcal{U}(0.04, 0.35)$ d \\
		$\tau_b$ & Leading-tail opacity $e$-folding time & $\log\mathcal{U}(0.008, 0.08)$ d \\
		$g$ & Opacity-profile decay exponent & $\mathcal{U}(0.30, 2.50)$ \\
		$A_f$ & Trailing-tail opacity amplitude$^{d}$ & $\mathcal{U}(0.20, 3.00)$ \\
		$A_b$ & Leading-tail opacity amplitude$^{d}$ & $\mathcal{U}(0.20, 3.00)$ \\
		$\ln j_{\mathrm{ph}}$ & $\ln$(additional CHEOPS flux jitter) & $\mathcal{U}(-10, -2)$ \\
		$f_0$ & Constant relative flux offset & $\mathcal{U}(-0.01, 0.01)$ \\
		\hline
		\multicolumn{3}{l}{\textit{KPF radial velocities (each visit)}} \\
		$\gamma$ & Systemic-velocity offset & $\mathcal{U}(-100, 100)$ m\,s$^{-1}$ \\
		$\dot{\gamma}$ & Linear velocity trend & $\mathcal{U}(-200, 200)$ m\,s$^{-1}$\,d$^{-1}$ \\
		$\sigma_{\mathrm{RV}}$ & Additional RV jitter & $\mathcal{U}(0, 10)$ m\,s$^{-1}$ \\
		\hline
	\end{tabular}

	\vspace{4pt}
	{\footnotesize \raggedright
	$^{a}$Free in the Adopted model only; fixed at zero in the No-CBV and Fixed-radius models.\\
	$^{b}$$\mathcal{U}(-0.07,-0.02)$, $\mathcal{U}(-0.05,0.01)$ and $\mathcal{U}(-0.03,0.04)$ d for visits 1, 2 and 3 respectively.\\
	$^{c}$Shared by the core and every tail particle in the Adopted and No-CBV models; the core alone in the Fixed-radius model, where tail particles are held at $0.10\,R_\star$.\\
	$^{d}$$\log\mathcal{U}(10^{-4}, 0.05)$ in the Fixed-radius model.\par}
\end{table}

\begin{table}[p]
	\centering
	\caption{\textbf{Posterior constraints on every free parameter of the three joint CHEOPS+KPF model variants.} Posterior medians with 16th/84th-percentile confidence intervals. Subscripts 1, 2 and 3 denote the three visits; -- marks a parameter not present in that variant.}
	\label{tab:posteriors}

	\scriptsize
	% \setstretch{1}
	\setlength{\tabcolsep}{14pt}
	\begin{tabular}{lccc}
		\hline
		Parameter & Adopted & No CBV & Fixed tail radius \\
		\hline
		\multicolumn{4}{l}{\textit{Shared parameters}} \\
		\hline
		$\lambda$ (deg) & $13.76^{+21.95}_{-23.09}$ & $7.91^{+24.33}_{-25.89}$ & $18.95^{+24.30}_{-30.07}$ \\
		$v\sin i_\star$ (km\,s$^{-1}$) & $1.796^{+0.253}_{-0.223}$ & $1.820^{+0.235}_{-0.202}$ & $1.898^{+0.346}_{-0.254}$ \\
		$b$ & $0.034^{+0.033}_{-0.022}$ & $0.036^{+0.029}_{-0.023}$ & $0.032^{+0.032}_{-0.021}$ \\
		$v_{cb}$ (m\,s$^{-1}$) & $-127^{+277}_{-232}$ & -- & -- \\
		\hline
		\multicolumn{4}{l}{\textit{CHEOPS visit 1}} \\
		\hline
		$t_{0,1}$ (d) & $-0.0414^{+0.0020}_{-0.0020}$ & $-0.0423^{+0.0023}_{-0.0021}$ & $-0.0419^{+0.0025}_{-0.0024}$ \\
		$r_{p,1}$ & $0.00569^{+0.00028}_{-0.00023}$ & $0.00462^{+0.00035}_{-0.00024}$ & $0.00377^{+0.00286}_{-0.00193}$ \\
		$\tau_{f,1}$ (d) & $0.1273^{+0.0022}_{-0.0023}$ & $0.1271^{+0.0027}_{-0.0025}$ & $0.1276^{+0.0028}_{-0.0027}$ \\
		$\tau_{b,1}$ (d) & $0.02715^{+0.00096}_{-0.00092}$ & $0.02727^{+0.00083}_{-0.00084}$ & $0.02723^{+0.00099}_{-0.00098}$ \\
		$g_{1}$ & $1.083^{+0.022}_{-0.022}$ & $1.082^{+0.025}_{-0.025}$ & $1.085^{+0.027}_{-0.027}$ \\
		$A_{f,1}$ & $1.58^{+0.13}_{-0.14}$ & $2.41^{+0.29}_{-0.32}$ & $0.00514^{+0.00010}_{-0.00010}$ \\
		$A_{b,1}$ & $1.53^{+0.19}_{-0.19}$ & $2.23^{+0.29}_{-0.34}$ & $0.00486^{+0.00045}_{-0.00047}$ \\
		$\ln j_{\mathrm{ph},1}$ & $-8.056^{+0.032}_{-0.031}$ & $-8.054^{+0.033}_{-0.031}$ & $-8.052^{+0.036}_{-0.036}$ \\
		$f_{0,1}$ ($10^{-5}$) & $7.50^{+1.77}_{-1.93}$ & $7.08^{+2.00}_{-1.91}$ & $7.09^{+2.06}_{-2.12}$ \\
		\hline
		\multicolumn{4}{l}{\textit{CHEOPS visit 2}} \\
		\hline
		$t_{0,2}$ (d) & $-0.0200^{+0.0016}_{-0.0015}$ & $-0.0202^{+0.0018}_{-0.0017}$ & $-0.0207^{+0.0019}_{-0.0017}$ \\
		$r_{p,2}$ & $0.00528^{+0.00062}_{-0.00027}$ & $0.00626^{+0.00047}_{-0.00045}$ & $0.00341^{+0.00251}_{-0.00168}$ \\
		$\tau_{f,2}$ (d) & $0.1140^{+0.0015}_{-0.0015}$ & $0.1136^{+0.0017}_{-0.0017}$ & $0.1136^{+0.0019}_{-0.0018}$ \\
		$\tau_{b,2}$ (d) & $0.02885^{+0.00060}_{-0.00061}$ & $0.02900^{+0.00054}_{-0.00055}$ & $0.02871^{+0.00068}_{-0.00069}$ \\
		$g_{2}$ & $1.168^{+0.019}_{-0.019}$ & $1.168^{+0.020}_{-0.021}$ & $1.167^{+0.022}_{-0.022}$ \\
		$A_{f,2}$ & $2.22^{+0.25}_{-0.45}$ & $1.58^{+0.26}_{-0.22}$ & $0.00623^{+0.00009}_{-0.00010}$ \\
		$A_{b,2}$ & $2.09^{+0.30}_{-0.43}$ & $1.48^{+0.23}_{-0.19}$ & $0.00577^{+0.00039}_{-0.00037}$ \\
		$\ln j_{\mathrm{ph},2}$ & $-8.376^{+0.045}_{-0.047}$ & $-8.375^{+0.047}_{-0.051}$ & $-8.375^{+0.047}_{-0.047}$ \\
		$f_{0,2}$ ($10^{-5}$) & $-0.67^{+1.33}_{-1.36}$ & $-0.93^{+1.50}_{-1.51}$ & $-0.85^{+1.56}_{-1.52}$ \\
		\hline
		\multicolumn{4}{l}{\textit{CHEOPS visit 3}} \\
		\hline
		$t_{0,3}$ (d) & $-0.0008^{+0.0029}_{-0.0024}$ & $0.0000^{+0.0030}_{-0.0027}$ & $0.0005^{+0.0042}_{-0.0036}$ \\
		$r_{p,3}$ & $0.00456^{+0.00034}_{-0.00026}$ & $0.00519^{+0.00045}_{-0.00037}$ & $0.00479^{+0.00390}_{-0.00265}$ \\
		$\tau_{f,3}$ (d) & $0.1094^{+0.0028}_{-0.0029}$ & $0.1089^{+0.0029}_{-0.0030}$ & $0.1094^{+0.0037}_{-0.0034}$ \\
		$\tau_{b,3}$ (d) & $0.02507^{+0.00095}_{-0.00089}$ & $0.02519^{+0.00102}_{-0.00097}$ & $0.02519^{+0.00136}_{-0.00122}$ \\
		$g_{3}$ & $0.959^{+0.023}_{-0.025}$ & $0.956^{+0.024}_{-0.025}$ & $0.956^{+0.030}_{-0.027}$ \\
		$A_{f,3}$ & $2.17^{+0.29}_{-0.28}$ & $1.67^{+0.30}_{-0.27}$ & $0.00451^{+0.00016}_{-0.00021}$ \\
		$A_{b,3}$ & $2.08^{+0.32}_{-0.35}$ & $1.65^{+0.24}_{-0.26}$ & $0.00455^{+0.00066}_{-0.00069}$ \\
		$\ln j_{\mathrm{ph},3}$ & $-8.103^{+0.029}_{-0.030}$ & $-8.100^{+0.025}_{-0.026}$ & $-8.100^{+0.032}_{-0.033}$ \\
		$f_{0,3}$ ($10^{-5}$) & $-6.79^{+1.28}_{-1.28}$ & $-6.83^{+1.34}_{-1.32}$ & $-6.80^{+1.42}_{-1.47}$ \\
		\hline
		\multicolumn{4}{l}{\textit{KPF visit 1}} \\
		\hline
		$\gamma_{1}$ (m\,s$^{-1}$) & $0.82^{+0.41}_{-0.40}$ & $1.00^{+0.40}_{-0.41}$ & $0.94^{+0.43}_{-0.45}$ \\
		$\dot{\gamma}_{1}$ (m\,s$^{-1}$\,d$^{-1}$) & $-6.03^{+3.43}_{-3.66}$ & $-6.80^{+3.75}_{-3.90}$ & $-6.64^{+4.03}_{-4.23}$ \\
		$\sigma_{\mathrm{RV},1}$ (m\,s$^{-1}$) & $0.39^{+0.28}_{-0.24}$ & $0.49^{+0.28}_{-0.28}$ & $0.42^{+0.32}_{-0.28}$ \\
		\hline
		\multicolumn{4}{l}{\textit{KPF visit 2}} \\
		\hline
		$\gamma_{2}$ (m\,s$^{-1}$) & $-0.17^{+0.18}_{-0.18}$ & $-0.08^{+0.21}_{-0.20}$ & $-0.11^{+0.20}_{-0.21}$ \\
		$\dot{\gamma}_{2}$ (m\,s$^{-1}$\,d$^{-1}$) & $5.97^{+1.78}_{-1.71}$ & $6.03^{+1.46}_{-1.44}$ & $6.02^{+1.84}_{-1.76}$ \\
		$\sigma_{\mathrm{RV},2}$ (m\,s$^{-1}$) & $0.38^{+0.24}_{-0.23}$ & $0.40^{+0.24}_{-0.23}$ & $0.37^{+0.25}_{-0.24}$ \\
		\hline
		\multicolumn{4}{l}{\textit{KPF visit 3}} \\
		\hline
		$\gamma_{3}$ (m\,s$^{-1}$) & $-1.28^{+0.30}_{-0.31}$ & $-1.21^{+0.31}_{-0.30}$ & $-1.18^{+0.35}_{-0.35}$ \\
		$\dot{\gamma}_{3}$ (m\,s$^{-1}$\,d$^{-1}$) & $-3.79^{+1.44}_{-1.45}$ & $-3.25^{+1.44}_{-1.43}$ & $-3.30^{+1.66}_{-1.67}$ \\
		$\sigma_{\mathrm{RV},3}$ (m\,s$^{-1}$) & $0.54^{+0.20}_{-0.22}$ & $0.53^{+0.25}_{-0.27}$ & $0.57^{+0.24}_{-0.26}$ \\
		\hline
		\multicolumn{4}{l}{\textit{Model evidence}} \\
		\hline
		$\ln\mathcal{Z}$ & $24213.11\pm0.43$ & $24210.42\pm0.44$ & $24205.22\pm0.46$ \\
		$\Delta\ln\mathcal{Z}$ & $0.00$ & $-2.69$ & $-7.89$ \\
		\hline
	\end{tabular}

	\vspace{4pt}
	{\scriptsize \raggedright
	Note: in the Fixed-radius model $r_p$ is the core radius ratio only (tail particles held at $0.10\,R_\star$) and $A_f$, $A_b$ are expressed in units of equivalent $0.10\,R_\star$ tail clumps, so those rows are not directly comparable with the other two columns. $\Delta\ln\mathcal{Z}$ is quoted relative to the Adopted model.\par}
\end{table}

% \bibliography{refs}% common bib file
% %% if required, the content of .bbl file can be included here once bbl is generated
% %%\input sn-article.bbl

\end{document}